# Numerical Reproducibility: Run-to-Run Numerical Variations in an Exascale Computer

Evidence from ResNet-50 ImageNet Training on Aurora

Subrata Goswami, Anthony-Trung Nguyen, Intel Corp, CA, USA

## ABSTRACT

Reproducible training results require reproducible numerical accuracy across nodes and across time. It is useful in that context for the run-to-run variation of accuracy to be known and reasonably constrained. We characterize the empirical distribution of Top-1 accuracy for ResNet-50 trained on ImageNet-1k.

Across 340 instances drawn from 7 cluster wide runs, each using 2052 tiles (171 nodes), final top-1 accuracy spans 0.7062 to 0.7307, a spread of 2.45 percentage points, with relative standard deviation of 0.0056.

We show that this variation is not a consequence of scale alone: variations also appear at a single rank on a separate A100-based platform, even with all of the framework determinism controls that were available at the time of the experiment enabled.

As a positive control, we report a pipeline change that moves image augmentation to the GPU and costs 3.6 to 8.3 percentage points of accuracy, an effect several times larger than the run-to-run spread.

We conclude that single-run accuracy measurements are statistically unsound and recommend adopting a variance-aware range when interpreting large-scale training results. This work also provides practical guidance for reasoning about reproducibility concerns in modern AI workloads like LLM, VLM, etc.

## 1 Introduction

Qualification workloads for large-scale deep learning systems are commonly expressed as time-to-quality targets: a model is trained until it reaches certain accuracy. The same idea is also used in MLPerf training categories. This convention implicitly treats the final accuracy value as a stable scalar measurement. In practice, however, training accuracy is the outcome of a long numerical trajectory influenced by floating-point reduction order, kernel scheduling, data ordering, library implementations, and system-level effects. On near-production exascale systems, where hardware, firmware, communication libraries, and software stacks are still being tuned, we expect the measured accuracy of otherwise identical runs to vary even more.

This paper characterizes that variance empirically using ResNet-50 training on ImageNet-1k as a controlled and well-understood workload. We focus on the near-production Aurora exascale system. We collected 340 completed training instances across 7 cluster-wide executions, each instance using 2052 tiles or GPUs. Rather than reporting a single best or representative accuracy, we measured the distribution of final Top-1 accuracy and completion time. This allows the benchmark result to be interpreted statistically: as a distribution with a mean, spread, and confidence level, rather than a single deterministic value.

The results show that run-to-run numerical variation is measurable, repeatable, and relevant to benchmark interpretation. Across the Aurora runs, final Top-1 accuracy spans 0.7062 to 0.7307, a 2.45 percentage-point range, while the relative standard deviation remains small at 0.0056. We further show that scale is not a necessary condition for this behavior: variations also appear in a single-rank control experiment on a single A100 GPU of Polaris with all framework determinism controls enabled that were available at the time of the experiment. As a positive control, we also evaluate a pipeline change that moves image augmentation to the GPU and observe a much larger accuracy degradation, confirming that the methodology can distinguish intrinsic run-to-run variance from substantive workload changes.

The primary contributions are threefold. First, we report a large-sample empirical distribution of Top-1 accuracy for an exascale-scale ResNet-50/ImageNet workload, showing bounded but measurable accuracy variation. Second, we use isolation experiments to narrow the interpretation of that variation and separate it from large systematic effects such as altered augmentation semantics. Third, we argue for variance-aware benchmark criteria in which outcomes are ideally evaluated using repeated measurements or an explicitly stated uncertainty range. For example, a reported best accuracy of 0.90 should be interpreted with an accompanying expected range rather than as a deterministic scalar.

The remainder of the paper reviews related work, describes the Aurora and Polaris platforms, presents the experimental methodology and measured distributions, and discusses implications for reproducible deep learning benchmarking.

## 2 Prior Work

Large-batch optimization for ImageNet established the role of layer-wise adaptive methods, especially LARS, for preserving convergence at high global batch sizes where vanilla SGD often degrades [1, 2, 3]. Early results showed that warmup and learning-rate scaling can recover baseline accuracy while substantially reducing time to train, motivating their adoption in system-scale acceptance workloads.

Benchmark practice in MLPerf further codified this space by defining reproducible training targets, time-to-quality metrics, and reference convergence behavior for ResNet-50 [5]. These rules provide an external anchor for validating whether a platform-specific run is broadly in-family, even when framework versions, precision modes, and communication stacks differ across systems.

A parallel thread of work studies determinism and reproducibility in deep learning software [6, 7, 8]. Even with fixed seeds and deterministic operator settings, outcomes can vary because of floating-point non-associativity, kernel scheduling differences, data-order effects, and implementation details in fused or reduced-precision paths. In distributed settings, these sensitivities are amplified by collective reduction order and overlap strategies.

Communication-focused studies, including NCCL analyses and synthesis approaches such as TACCL [6, 7], show that collective-algorithm choices affect both performance and numerical trajectory [9, 10]. Related work on straggler mitigation and hierarchical synchronization highlights that systems interventions intended to improve throughput can also perturb optimization dynamics [8]. This literature motivates treating run-to-run variation as a first-class measurement target, not merely noise around a mean.

# 3 System Descriptions

## 3.1 Aurora

The Aurora supercomputer, housed at the Argonne Leadership Computing Facility (ALCF), was, at the time of the experiments, a near-production exascale system based on the HPE Cray EX platform [11]. It features a theoretical peak performance exceeding 2 exaflops and has achieved 1.012 exaflops on the High-Performance Linpack (HPL) benchmark. The system architecture consists of 10,624 compute nodes, distributing workloads across 21,248 Intel Xeon CPU Max Series processors and 63,744 Intel Data Center GPU Max Series accelerators. Each accelerator contains two GPU tiles. Intra-node communication is handled through dedicated scale-up links called XeLinks. For inter-node communication, Aurora relies on the HPE Slingshot interconnect network configured with 84,992 fabric endpoints.

## 3.2 Reference Platform - Polaris

Polaris, an NVIDIA A100-based supercomputer at Argonne, was used as the cross-platform reference [12]. Each of the 560 compute nodes in the Polaris supercomputer is built on an HPE Apollo 6500 Gen10+ architecture that features a single 32-core AMD EPYC "Milan" 7543P host processor paired with 512 GB of DDR4 system memory. This CPU drives four NVIDIA A100 Tensor Core GPUs, each equipped with 40 GB of HBM2 memory, which communicate peer-to-peer over a high-speed, node-local NVLink mesh delivering 600 GB/s of bidirectional bandwidth. While the host CPU connects to this GPU cluster via PCIe Gen4 lanes, external communication is handled by two HPE Slingshot 11 "Cassini" Network Interface Cards (NICs). These dual 200 Gbps fabric endpoints provide an aggregate injection bandwidth of 50 GB/s per node, linking the node directly into the system's global Dragonfly network topology.

Both Intel Data Center GPU Max Series accelerators and NVIDIA A100 GPUs have broadly comparable FP32 compute capability, at approximately 20 TFLOP/s per device.

## 3.3 Software Stacks

The software stack on Aurora consisted of SLES Linux, HP PBS, Level Zero driver, oneAPI libraries, and PyTorch.

The software stack on Polaris was similar and consisted of SLES Linux, PBS, the NVIDIA driver, CUDA libraries, and PyTorch.

# 4 Challenges of Near-Production Systems

## 4.1 Dataset Staging on Diskless Nodes

Reading ImageNet from the parallel filesystem made a 90-epoch run take hours. Moreover, the Lustre file system was not designed to scale to 10K nodes exercising high throughput data I/O. As no node-local storage is available, the 150 GB dataset was staged into /tmp ramdisk of each node. /tmp is backed by 1 TB DRAM of CPU memory on each node. Staging used a two-step scheme: first a single copy to a root node, followed by high bandwidth MPI broadcast to the remaining nodes. Staging from /tmp eliminated the I/O bottleneck in two ways: the dataset was parallelized across nodes, and the RAM file system provided ultrafast I/O.

Some hardware instability during the near-production period required additional node filtering prior to data collection runs. Hence every data-collection run was preceded by a set of tests that identified deficient nodes and fabric end points. The deficient nodes were then removed from data collection runs.

# 5 Experiment Description

## 5.1 Model, Dataset and Optimizer

ResNet-50 v1.5 on ImageNet-1k. Because of the large global batch size, LARS optimizer instead of SGD is used.

## 5.2 Hyperparameters

Per-rank batch size 16, base learning rate 21.2, momentum 0.94, 16 warmup epochs, weight decay 2.5e-5 and label smoothing 0.1. The hyper-parameters were used as is from previously published MLPerf results. No hyper-parameter search was conducted to find a better set.

## 5.3 Execution Instances and Data Collection

In the experiments, multiple instances were run to fill as much of the available cluster as possible. Each instance used 171 nodes or 2052 ranks. Seven runs contributed between 39 and 53 completed instances each, for 340 instances in total. Each instance logged output to the /tmp directory, and a post-processing chain later downloaded and consolidated the logs into the Lustre file system.

# 6 Establishing a Baseline

We compared ResNet-50 convergence of Aurora with Polaris which has a similar software stack with same hyperparameters. Figure 1 shows that after approximately epoch 40, both systems have indistinguishably similar accuracy. Aurora’s higher throughput is attributable to its higher scale-out network capacity. This experiment used a micro-batch size of 256 with 264 ranks on Aurora and 256 ranks on Polaris.

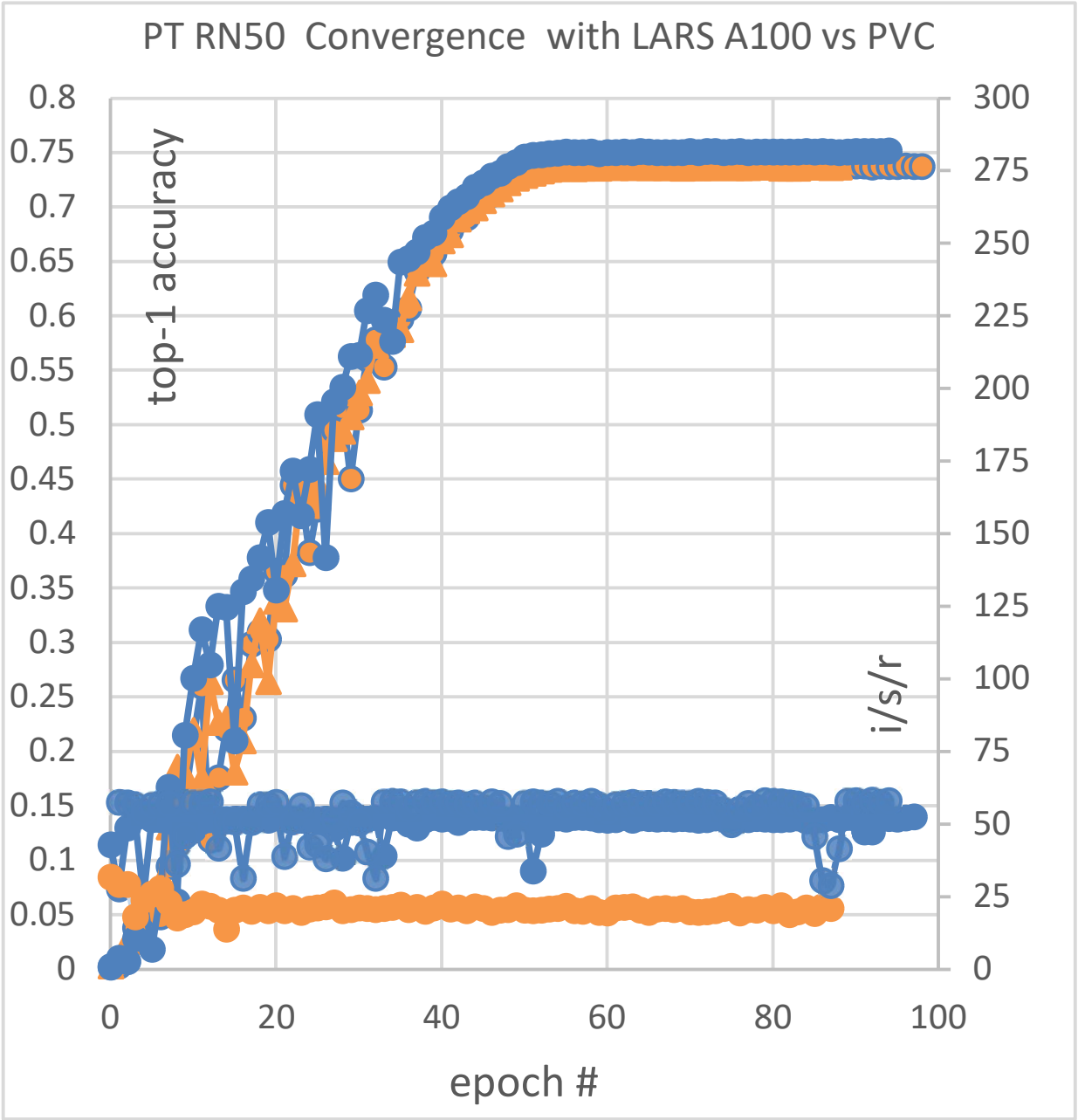

**Figure 1: Convergence – LARS – Aurora (blue) vs Polaris (green). The lower two curves show throughput. Aurora shows better throughput due to more scale-out NICs.**

# 7 Experimental Results

## 7.1 Distribution of Top-1 Accuracy

Over the aggregated 340 instances, the basic statistics were: min 0.7062, max 0.7307, mean 0.7213, standard deviation 0.00404, giving a 0.0245 spread. The following figure shows a histogram of the aggregate of all instances. The peak histogram bucket is at around 0.7221.

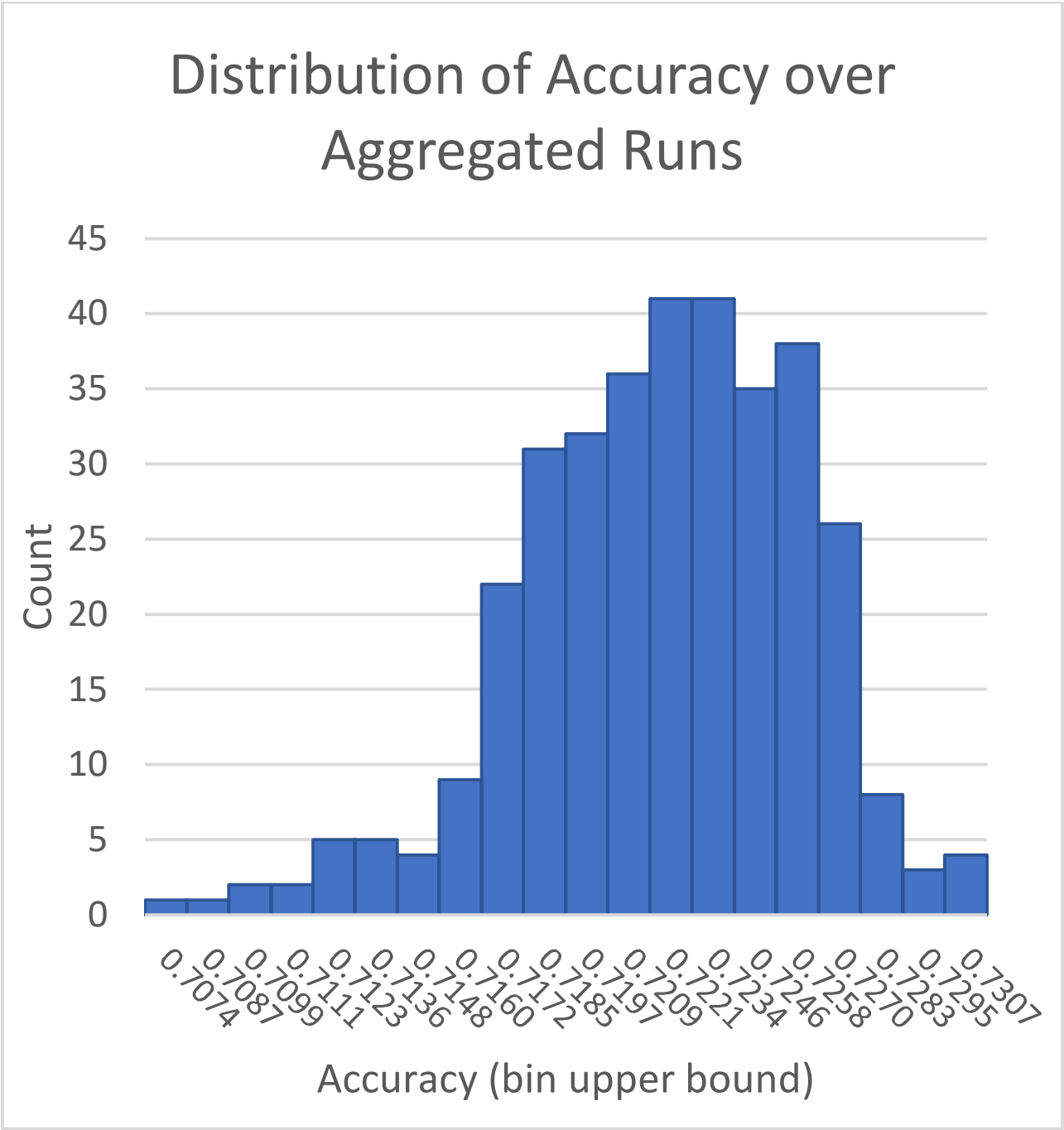

**Figure 2: Distribution of Top-1 accuracy over 340 runs.**

## 7.2 Per-run Top-1 Accuracy Variations

The max - min varied from 0.0024 to 0.0125. Per-run relative standard deviation (RSD) ranges from 0.0043 to 0.00636, which indicates low variations. The chart for each of the run is visually similar with peaks at about 0.7225 – Figure 3.

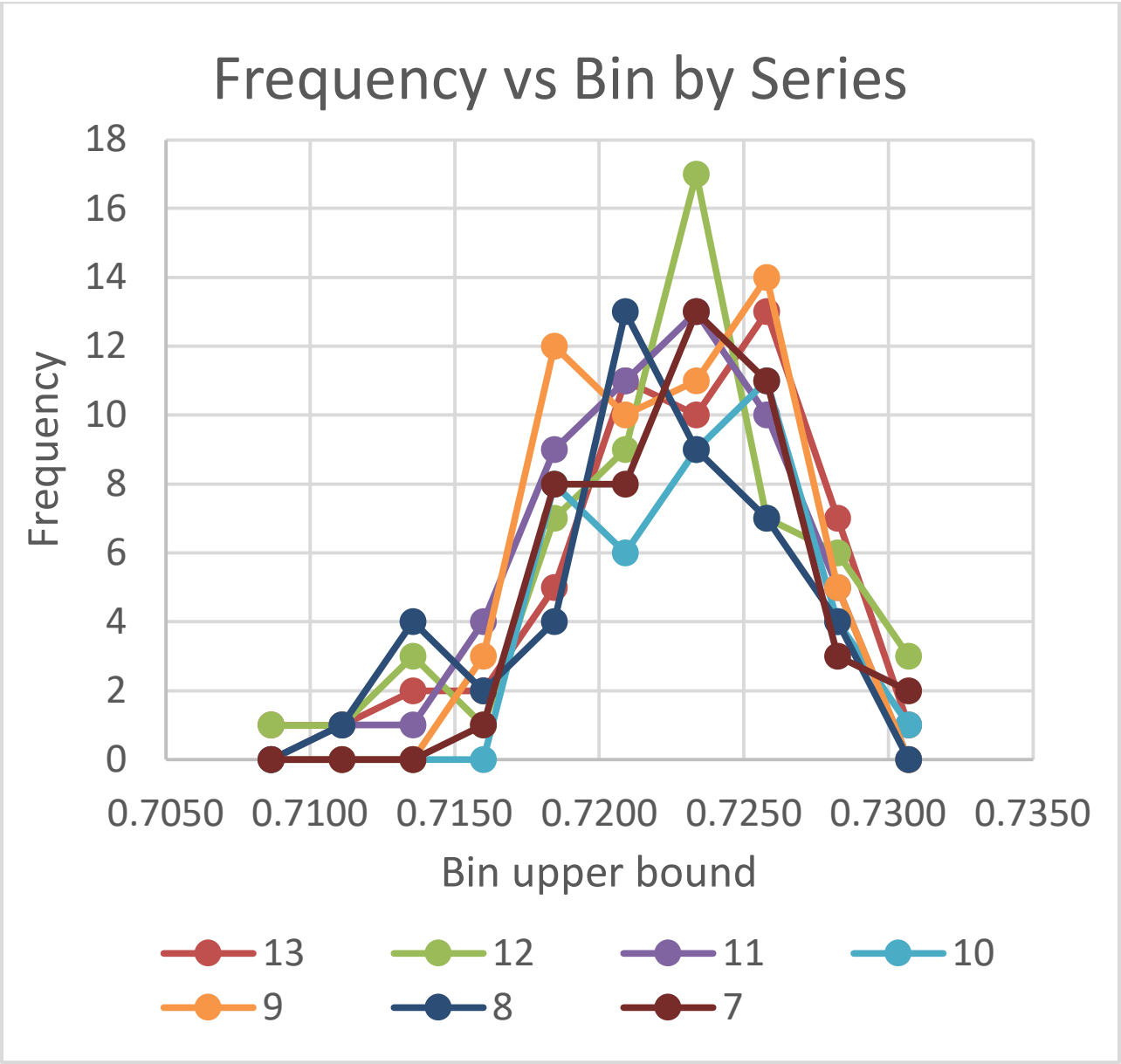

**Figure 3: Per-instance distributions of Top-1 accuracy over 7 runs.**

### 7.3 Completion Time Variation

Variation was also observed in 90-epoch completion time across instances, as shown in the following figure. The maximum-minus-minimum completion-time difference is 18.4 seconds, and the standard deviation is 3.8 seconds. Both are small relative to the mean completion time of 331 seconds.

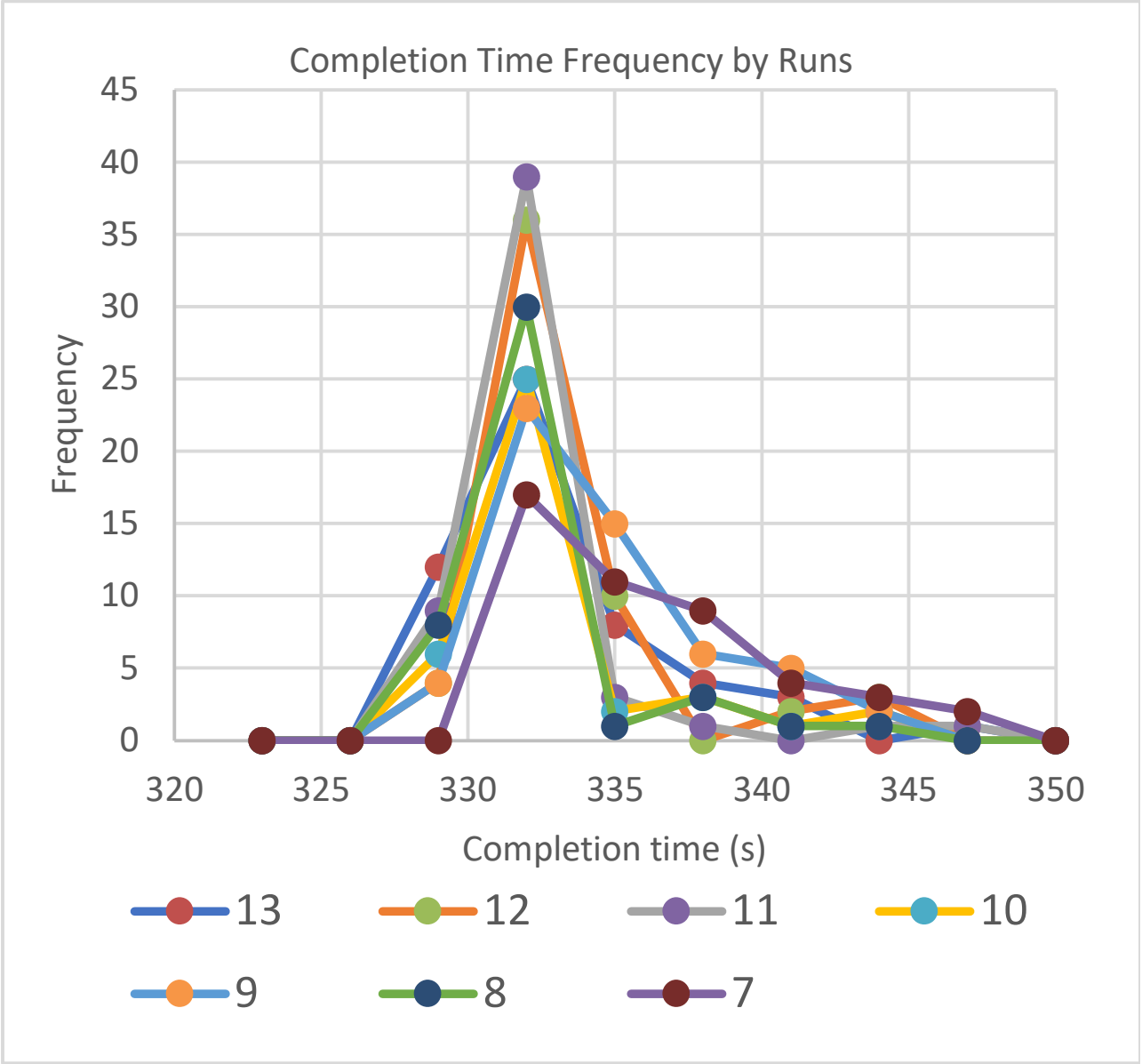

**Figure 4: Completion-time variation across runs.**

## 8 Isolating the Source of Variation

### 8.1 Single-Rank Control

Variations persisted for a single-rank CIFAR-10 run on a single A100 on Polaris with all framework determinism settings enabled (available at the time of experiments). Neither scale nor collective communication is therefore necessary to produce variations.

### 8.2 Positive Control: GPU-Side Augmentation

Moving RandomCrop, RandomFlip and Normalize to the GPU reduced final top-1 accuracy from 0.7231 to 0.6406 when images were resized to 224x224, and from 0.7235 to 0.6872 at 256x256: losses of 8.25 and 3.63 percentage points respectively. The effect tracks the crop headroom left by the resize, indicating lost augmentation strength rather than a numerical fault. Throughput also fell by 3 to 6 percent. This confirms that the setup can resolve genuine differences.

### 8.3 Open Questions

The question of eliminating run-to-run variations in a large distributed cluster is an unsolved problem. In recent years there have been efforts at all layers of the stack to bring more numerical determinism.

There are also many additional sources of variability in a large distributed system that are not present in a single process. Chip to chip variations, node-to-node variations, collective associativity indeterminism, etc.

Variations at the single-process level include kernel reduction order, kernel launch order, and other low-level scheduling effects.

Given the variations observed in numerical accuracy, even on a near-production system, concerns about the reproducibility of AI results are easy to understand. Claims of best results on any benchmark suite are likely to vary in light of this observation. Based on our measurements, we offer the rounded value of the RSD we observed, 0.005, as the expected variation for a benchmark result.

The following table shows the aggregate variations for both Top-1 accuracy and completion time.

| Metric | Top-1 | Time (s) |
| --- | --- | --- |
| Mean | 0.7213 | 331.726 |
| Median | 0.7216 | 329.803 |
| Min | 0.7062 | 328.412 |
| Max | 0.7307 | 346.851 |
| Std-dev | 0.00404 | 3.844 |
| Rel. std-dev | 0.56% | 1.16% |

**Table 1: Summary statistics of Top-1 accuracy and completion-time variation.**

The observed completion-time variation was more than 2x the numerical variation. Completion-time variation is less consequential than numerical variation, as long as it stays below some margin of error (say < 5%). However, the question remains why completion-time variation is higher. Both are FP32 numbers. One explanation is that the precision available near 0 is much higher than at 320: at 0.72 and 331.7, the precisions are $59.605 \times 10^{-9}$ and $30.518 \times 10^{-6}$, respectively. Another contributor could be that accuracy is measured over 50 samples for each class, whereas time is measured from just one sample.

## 9 Conclusion

We characterized run-to-run numerical variation in large-scale ResNet-50 ImageNet training on a near-production exascale system. Across 340 instances from 7 runs on Aurora, final Top-1 accuracy remained fairly bounded but varied measurably, with values ranging from 0.7062 to 0.7307. A single-rank control on Polaris (A100) showed that scale and collective communication are not necessary conditions for such variations. In contrast, a GPU-side augmentation change produced a substantially larger and clearly distinguishable accuracy shift. These results support variance-aware interpretation of time-to-quality and best-accuracy claims: large-scale benchmark results should ideally be reported as distributions. However, because of the cost involved, it may not be feasible to run 30+ experiments. At a minimum, top benchmark claims should be viewed as a sample from a distribution (Gaussian?).

## 10 AI Use Disclosure

Generative AI tools were used to assist with editorial polishing, formatting review, and preparation of this manuscript. The authors reviewed and take responsibility for all final text, claims, experimental descriptions, and reported results. Generative AI tools were not used to generate experimental results, fabricate data, or replace scientific validation.

## 11 Ethics Statement

This work studies reproducibility and numerical variation in large-scale deep learning benchmarks. It does not introduce human-subject data, personally identifiable information, or new deployed decision systems. The primary ethical consideration is transparent reporting: benchmark claims should communicate uncertainty so that downstream readers do not overinterpret single-run measurements.

## 12 Reproducibility Statement

The manuscript reports the model, datasets, platforms, optimizer, key hyperparameters, number of runs, and aggregate statistics used in the study. Before submission, the authors should verify whether code, exact software versions, launch scripts, random-seed policy, and log-processing scripts can be shared or described in an appendix or supplementary material without violating facility or organizational policies.

## ACKNOWLEDGMENTS

The authors thank the facilities, Intel and ANL, and system teams therein who made the computing resources used in this study available.